\pdfoutput=1
\documentclass{article}

\usepackage{arxiv}

\usepackage[utf8]{inputenc}
\usepackage[T1]{fontenc}
\usepackage{microtype}
\usepackage{graphicx}
\usepackage{authblk}

\usepackage{amsmath,amssymb,amsthm,mathtools}
\usepackage{enumitem}  
\usepackage{float} 
\usepackage[colorlinks=true,allcolors=blue]{hyperref}

\newtheorem{theorem}{Theorem}
\newtheorem{lemma}{Lemma}
\newtheorem{proposition}{Proposition}
\newtheorem{corollary}{Corollary}
\theoremstyle{definition}

\newtheorem{remark}{Remark}

\title{Identification of a Time-Dependent Risk-Free Rate in the Black--Scholes Equation from the Time Trace of an Option Price}
\renewcommand{\shorttitle}{Identification of a Time-Dependent Risk-Free Rate}
\date{}

\author[1,2]{Durdimurod Durdiev\thanks{Corresponding author: \texttt{durdievdd@gmail.com}, ORCID: \href{https://orcid.org/0000-0002-6054-2827}{0000-0002-6054-2827}}}
\author[2]{Maraljon Kadirova}
\affil[1]{Romanovskiy Institute of Mathematics, Uzbekistan Academy of Sciences, Tashkent, Uzbekistan}
\affil[2]{Bukhara State University, Bukhara, Uzbekistan}

\begin{document}

\maketitle

\begin{abstract}
We study an inverse problem for the Black-Scholes equation with an unknown time-dependent short-term interest rate $r=r(t)$.
We first pose the forward  problem -- a terminal-value problem in a
weighted growth class, with no boundary condition at the degenerate boundary $s=0$  and prove that it is well posed, with the solution depending Lipschitz-continuously on $r(t)$.
Then, we investigate the inverse problem of recovering $r$ from the time trace of one option premium, and prove uniqueness, existence under explicit and admissible conditions on the data, and an exact reconstruction formula. It is shown that the problem is ill-posed with a loss of exactly one derivative, and a conditional stability estimate of Hölder type with an exponent of $1/2$ is established on a compact admissible class. We prove that commonly used alternative data—a ``snapshot'' of prices across strike prices at a fixed point in time determine a unique real number while leaving an infinite-dimensional set of admissible values for the rate; moreover, this observation is causal in nature: data over the interval $[t_1, T]$ carry no information about the rate $r$ over the interval $[0, t_1)$. A version of the put-call parity relationship allows for the recovery of the parameter $r$ without knowledge of volatility and under conditions where the problem is optimally well-conditioned.
\end{abstract}



\section{Introduction}
The Black-Scholes model \cite{BS,Merton} provides the fundamental framework of partial differential equations for pricing European financial derivatives. In the classical formulation, the risk-free interest rate and volatility are constants, and the option price is the solution to a degenerate parabolic equation—considered in reverse time—subject to a specified condition at the time of expiration. Merton \cite{Merton} noted that the pricing theory is also applicable to the case of a deterministic, time-dependent interest rate;
in this instance, if the parameters are deterministic and time-dependent, the price is again determined by a Black-Scholes-type formula in which the parameters are replaced by their average values over the remaining life of the contract \cite{Merton,RM}. In practice, the short-term rate is not constant: the term structure of discount rates changes over the life of the option, and the rate implied by the option prices themselves—as opposed to the rate quoted in the money market—is a figure that warrants independent attention. 

For a stock price $s\in(0,\infty)$ and a time $t\in(0,T)$, where $T>0$ is the
fixed expiry, the price $V(s,t)$ of the option  satisfies
\begin{equation}\label{eq:bs}
\frac{\partial V}{\partial t}
+ \frac{1}{2}\sigma^2 s^2\frac{\partial^2 V}{\partial s^2}
+ r(t)s\frac{\partial V}{\partial s}
- r(t)V = 0,
\end{equation}
where $\sigma=\mathrm{const}>0$ is the volatility and $r(t)$ is the interest rate. In the
forward  problem $r(t)$ is prescribed; in the inverse problem in this paper this coefficient  is unknown
and has to be determined from observed option prices.

The recovering  of a coefficient of (\ref{eq:bs}) from market prices is a coefficient
inverse problem for a parabolic equation in the sense of \cite{LRS,Isakov}; such type of  problems are
typically ill posed in the sense of Hadamard and require regularization \cite{TA,EHN}. The vast majority of the literature is devoted to the definition of volatility. Dupire \cite{Dupire} proved that the full surface of call option prices, defined in terms of strikes and maturities, determines the local volatility $\sigma(s,t)$ via a forward (dual) equation. Bouchouev  and Isakov \cite{BI97,BI} presented the first rigorous analysis of uniqueness, stability, and numerical recovery of the volatility coefficient from option prices with a single expiration date—based on linearization—thereby linking option pricing to the theory of inverse problems for partial differential equations. The variational calibration method was proposed by Lagnado and Osher \cite{LO}, while the approach based on optimal control theory was introduced by Jiang and Tao \cite{JT}. Crépey \cite{Crepey} analyzed the application of Tikhonov regularization to local volatility calibration within a generalized Black-Scholes model, and Egger and Engl \cite{EE} established the stability and convergence rate properties of Tikhonov regularization for the inverse problem of option pricing. Hein and Hofmann \cite{HH} studied the problem of determining a volatility depending solely on time and explained the nature of its ill-posedness by decomposing the forward operator into a well-posed nonlinear outer mapping and an ill-posed linear integration operator; this case is closest in spirit to the structure considered below.
Further developments include: the identification of implied volatility using optimal control methods (Deng, Yu, and Yang \cite{DYY}); convex regularization of local volatility models with an analysis of convergence rates (De Cezaro, Scherzer, and Zubelli \cite{DSZ}); the recovery of time-dependent volatility via linearization based on prices for two expiration dates (Isakov \cite{Isakov14}); and the numerical identification of time-dependent volatility from integral price observations (Georgiev and Vulkov \cite{GV20}). Recently, Liu and Dou \cite{LD} investigated the uniqueness and stability of the problem of recovering time-independent volatility from European call option prices and developed a Tikhonov regularization scheme, while
Klibanov, Shananin, Golubnichiy, and Kravchenko \cite{KSGK} used an ill-posed problem for the Black-Scholes equation—solved via the quasi-reversibility method employing Carleman estimates—to forecast option prices.

Significantly less is known about the {\it lower-order}  coefficients. Korolev, Kubo, and Yagola \cite{KKY} considered the parameter identification problem for a parabolic equation arising in the Black-Scholes model. Mitsuhiro and Ota \cite{MO} recovered the foreign interest rate values embedded in the drift coefficient of an exchange rate model using currency binary option prices and found that the implied drift depends on the strike price; Ota, Jiang, and Maki \cite{OJM} estimated the drift coefficient and volatility from binary option prices using Bayesian inference methods. Deng, Zhao, and Yang \cite{DZY} recovered the option drift parameter from market data using an approach based on optimal control theory, proving the existence and uniqueness of the solution to the corresponding minimization problem and justifying a gradient algorithm; Song, Deng, Li, and Cui \cite{SDLC} recently conducted a convergence analysis for this problem within the framework of a degenerate parabolic equation, thereby avoiding the need to artificially restrict the unbounded domain. Georgiev and Vulkov \cite{GV23} addressed the problem of simultaneously identifying time-dependent volatility and interest rates based on nonlocal price measurements, employing an optimization method that utilizes the adjoint equation. Conducted researches  indicate that recovering time-dependent financial coefficients from derivative prices constitutes a significant inverse problem. However, in these studies, the coefficient is recovered by minimizing a residual functional, with the analysis focusing primarily on the minimization problem and the numerical algorithm itself. To the best of our knowledge, there has been no clear description to date of precisely which data determine the time-dependent rate, the amount of information contained in a specific observation, or the degree of ill-posedness of the problem.

The fundamental difference between volatility and the interest rate recovering problems   lies in their respective roles within equation (\ref{eq:bs}). Volatility appears in the principal second-order term, whereas $r$ acts as a coefficient for the first- and zero-order terms of the Euler-type operator. Consequently, the parameter $r$ can be completely eliminated by rescaling the price variable and the solution itself (see Lemma~\ref{lem:reduction}). This type of structural reduction has no analogue in the local volatility problem; it fundamentally alters the identifiability landscape, rendering data that would be sufficient in the Dupire framework virtually inadequate for extracting meaningful information here.

The methodology of this work belongs to the broad class of inverse problems concerned
with determining time-dependent coefficients in evolution equations \cite{LRS,Isakov}.
For parabolic equations, the classical setting is the recovery of a time-dependent
coefficient $p(t)$ of the zero-order term from a point or integral observation.
Cannon, Lin and Xu \cite{CLX94} considered the determination of such a coefficient from
the value of the solution at an interior point. They reduced the problem to a transformed
one, proved convergence of the backward Euler scheme via the discrete maximum principle,
and observed that the error estimates for $p$ involve numerical differentiation of the
data. Kamynin \cite{Kam20} proved existence and uniqueness theorems for the simultaneous
determination of the two time-dependent lower coefficients (at $u$ and $u_x$) of a
nondivergent parabolic equation from an integral observation, with explicit bounds on
the coefficients in terms of the input data. Hussein, Lesnic and Ivanchov \cite{HLI14}
studied the simultaneous identification of time-dependent leading and lower-order
thermal coefficients in the heat equation from Cauchy boundary data; they established
unique solvability and, since the problems remain ill-posed, computed stable
reconstructions by minimizing a regularized nonlinear least-squares functional.
Durdiev and his co-authors have investigated closely related problems for parabolic
integro-differential equations.  Convolution-coefficient reconstruction problems for the integro-differential equation of a rigid heat conductor were studied in \cite{DJ22}, and the simultaneous determination of the energy--temperature and heat-conduction relaxation kernels from observations at two interior points was treated in \cite{DJA23}. A typical approach in such studies involves reducing the inverse
problem to a closed system of nonlinear Volterra-type integral equations and solving it
via the contraction mapping principle, which guarantees the local existence and
uniqueness of the solution. In the Black-Scholes model, the situation is different: after the reduction, it turns out that the observation at any given time depends on $r$ solely through a single scalar quantity; consequently, the inverse problem decomposes into a scalar equation solved {\it pointwise} and a Volterra equation of the {\it first} kind—essentially, a differentiation problem. This leads to the possibility of explicit reconstruction, to existence conditions formulated directly in terms of the initial data, and to a precise determination of the losses associated with differentiation. The ill-posedness of Volterra operators of the first kind is a classical result \cite{GorenfloVessella}. The Hölder exponent \(1/2\) arises from a finite-interval Landau--Kolmogorov-type interpolation inequality used to control the first derivative under an a priori Lipschitz bound \cite{Kolmogorov}.

Another aspect concerns the forward problem. Equation (\ref{eq:bs}) degenerates at $s=0$, and, according to the theory of equations with a non-negative characteristic form \cite{Fichera,OR}, a boundary condition cannot be prescribed on this boundary; instead, the uniqueness of the solution is ensured by a growth condition at infinity—analogous to the Cauchy problem in a Tikhonov-type class \cite{Friedman}. In numerical formulations, the half-line is often replaced by a bounded interval with artificial boundary conditions \cite{DZY,SDLC}. In the present work, the direct problem is formulated without such conditions.

We consider equation (\ref{eq:bs}) with a time-dependent risk-free rate $
r=r(t),\,  0\le r(t)\le\bar r,
$
and known constant volatility. The forward  problem is formulated as a well-posed problem with a prescribed terminal value in a class of functions with weighted growth, without imposing an  boundary condition at the degenerate boundary $s=0$. We prove the well-posedness of this problem and establish that the option price depends on the rate while satisfying the Lipschitz condition.

We study  the inverse problem of determining $r(t)$ from the time trace of a single option
premium,
\[
\varphi(t)=V(s_0,t),\qquad 0\le t<T,
\]
where $s_0>0$ is  given  fixed number. We prove uniqueness and derive explicit conditions on the initial data that are sufficient for the existence of a solution to the inverse problem. Under these conditions   the discount factor 
$D(t)=\exp{\Bigr(-\int\limits_t^Tr(\alpha) d \alpha\Bigl)}$ is first recovered,  
after which the rate function is obtained by differentiation, i.e. 
$
r(t)=D'(t)/D(t).$

Using this approach, the first stage demonstrates the property of Lipschitz stability within an admissible class satisfying a non-degeneracy condition. The second stage is equivalent to inverting a Volterra integral operator of the first kind. We show that the inverse problem entails the loss of exactly one derivative and establish a conditional H\"older-$\frac{1}{2}$ stability
estimate on a compact admissible class; this allows for a quantitative characterization of the ill-posedness, rather than merely noting the instability.

We also investigate the issue of data selection in the inverse problem. We prove that a complete ``snapshot'' of prices across various strikes at a fixed time does not allow to determine of the time-dependent rate: due to the reduction associated with the factor $D(t)$, such data determine only one real number, leaving an infinite-dimensional family of admissible rates that correspond to the same observed values. This distinguishes the problem under consideration from Dupire's problem \cite{Dupire,BI} and the problem of determining time-dependent volatility \cite{Isakov14}, in which prices specified over a range of strikes do indeed carry information about the unknown coefficient. Furthermore, we establish a causality property: if observations are available only on the interval $[t_1, T]$, then the data determine $r$ on $[t_1, T]$ and contain no information about $r$ on $[0, t_1)$. Thus, this inverse problem is naturally oriented in the direction from the expiration time backward in time.

The second recovery mechanism is based on the put-call parity relationship. If the prices of call $\varphi_{C}(t)=V^{\mathrm{call}}(s_{0},t),$  put options $\varphi_{P}(t)=V^{\mathrm{put}}(s_{0},t)$  with the same underlying asset price $s_0$ and strike price $K$ are known, the discount factor is determined directly by the formula
\[
D(t)=\frac{s_0-\varphi_C(t)+\varphi_P(t)}{K}.
\]
After this  the value $r=D'/D$ is found in the same way as before. This recovery method does not require knowledge of volatility, and its first stage is affine, which avoids the ill-conditioning characteristic of inverting a single pricing formula.

The main  contributions of the paper are as follows:
 a proof of uniqueness, explicit conditions for the existence of a solution (imposed on the input data), an exact reconstruction formula, and a precise conditional stability estimate for determining the function $r(t)$ from a single time-series realization of the option price; 
a characterization of the information content of alternative data: a ``snapshot'' of values across various strikes determines only a single number, and the observation itself is causal in nature;
 a volatility-independent reconstruction method based on the put-call parity relation.

To the best of our knowledge, such a combination of elements—a time-dependent risk-free rate as an unknown lower-order coefficient, an option premium time series as input data, an exact simplification of the discount factor expression, strict admissibility conditions, a characterization of derivative losses, as well as properties of causal identifiability and the possibility of parameter recovery without regard to volatility (based on put-call parity)—has not previously been addressed in the literature on the inverse Black-Scholes problem. Thus, the paper also clarifies the distinction between the interest rate identification problem and the much more extensively studied inverse problem of determining volatility.

The article is organized as follows. Section~\ref{sec:direct} formulates the direct problem and proves its well-posedness, including the Lipschitz estimate. Section~\ref{sec:inverse} formulates the inverse problem, proves the uniqueness of the solution (Theorem~\ref{thm:uniq}), and presents precise conditions for the existence of a solution (Theorem~\ref{thm:exis}) as well as an exact reconstruction formula (Corollary~\ref{cor:reconstruct}). Section~\ref{sec:illposed} proves the ill-posedness of the problem and establishes a conditional stability estimate of Hölder type with an exponent of $1/2$. Section~\ref{sec:degenerate} demonstrates the difficulties that arise when using alternative data. Section~\ref{sec:refine} presents two refined approaches: observation along a realized price trajectory and a volatility-independent variant based on put-call parity. Finally, Section~\ref{diss}   contains brief discussions of the obtained results and some open problems.
\section{The forward  problem}\label{sec:direct}

Let $ Q:=\left\{(s,t):0<s<\infty,\ 0\le t<T\right\} \,  \text{and}  \, \overline{Q}:=\left\{(s,t):0\leq s<\infty,\ 0\le t\leq T\right\}.$

We introduce the admissible class of coefficients
\begin{equation}\label{eq:class}
R=\bigl\{\,r\in C[0,T]\ :\ 0\le r(t)\le\bar r<\infty\,\bigr\}.
\end{equation}
 For each function $r\in R$, define
\begin{equation}\label{eq:discount}
 D(t)=e^{-\int_t^{T}r(\alpha)d\alpha},
\end{equation}
which  is called the \emph{discount factor} over $[t,T]$. It satisfies 
\begin{equation}\label{eq:Dprops}
  D'(t)=r(t)D(t),\qquad D(T)=1,\qquad e^{-\bar rT}\le D(t)\le1,\qquad D'\ge0.
\end{equation}
In contrast $r=D'/D=(\ln D)'$, so $r\mapsto D$ is a bijection of $R$ onto
\[
  \mathcal{D}=\bigl\{D\in C^{1}[0,T]:\ D(T)=1,\ 0\le D'/D\le\bar r\bigr\}.
\]
We write $n(x)=(2\pi)^{-1/2}e^{-x^{2}/2}$ and $N(x)=\int_{-\infty}^{x}n(\alpha)d \alpha,$
where $n$  and $N$  denote the  normal density and its  distribution function, respectively.

\subsection{Statement of the forward  problem}

\label{prob:D}
Given $\sigma>0$, $T>0$ and $r\in R$, and given a payoff $f\in C(0,\infty)$ with
$0\le f(s)\le C(1+s)$, find $V\in C^{2,1}(Q)\cap C( \overline{Q})$ satisfying
\begin{equation}\label{eq:pde}
  L_r V :=
\frac{\partial V}{\partial t}
+ \frac{1}{2}\sigma^2 s^2
\frac{\partial^2 V}{\partial s^2}
+ r(t)s\frac{\partial V}{\partial s}
- r(t)V =0 \quad \textit{in } Q    
\end{equation}
\begin{equation}\label{eq:terminal}
V(s,T)=f(s),\qquad s>0,
\end{equation}
\begin{equation}\label{eq:growth}
 |V(s,t)| \le C_{0}(1+s)\quad \textit{uniformly on} \, [0,T],    
\end{equation}
where $ C $ and $C_0$ are constants.
For a European call or put, respectively, the function $f$ is given by 
$$
f(s) =\left\{\begin{array}{l}
(s-K)^+, \quad \textit{for a call,}\\
(K-s)^+, \quad \textit{for a put,} 
\end{array}\right.\quad s > 0.
$$
 where
$K>0$  denotes the strike price of the option and $
x^+ := \max\{x,0\}.
$

\begin{lemma}\label{lem:reduction}
Let $r\in R$ and let  $D$ be defined by (\ref{eq:discount}). Set
\begin{equation}\label{eq:subst}
  \tau=T-t,\qquad \xi=\frac{s}{D(t)},\qquad V(s,t)=D(t)\,U(\xi,\tau).
\end{equation}
Then, the forward  problem (\ref{eq:pde})-(\ref{eq:growth}) reduces to the problem for $U(\xi,\tau):$
\begin{equation}\label{eq:reduced}
  \frac{\partial U}{\partial\tau}=\frac{1}{2}\sigma^{2}\xi^{2}\frac{\partial^{2}U}{\partial\xi^{2}},
  \qquad U(\xi,0)=f(\xi), \qquad \left|U(\xi,\tau)\right|\leq C_0(1+\xi),
\end{equation}
in which the  coefficient $r(t)$ enters  only through the  scalar function $D(t).$
\end{lemma}

\begin{proof}
From (\ref{eq:subst}), we obtain  $\partial_s\xi=1/D,$  $\partial_t\xi=-sD'/D^{2}=-r\xi,$ where the latter equality follows from (\ref{eq:Dprops}).  Hence $V_s=U_\xi$, $V_{ss}=U_{\xi\xi}/D.$ Here and throughout, the notation $\partial_s$ denotes $\frac{\partial}{\partial s}$. Substituting these expressions and $V_t=D'U-rD\xi U_{\xi}-DU_{\tau}$ into $L_rV$ and using $s=\xi D$, we get   the first equation in (\ref{eq:reduced}).  At $t=T,$ we have $\tau=0$, $D=1$, $\xi=s$, so (\ref{eq:terminal}) becomes $U(\xi,0)=f(\xi)$. Finally, by (\ref{eq:growth}), (\ref{eq:subst}), and $D\leq1$, we obtain $\left|U(\xi,\tau)\right|\leq C_0(1+\xi).$
\end{proof}

\subsection{Solvability}

\begin{theorem}[Existence, uniqueness, representation]\label{thm:direct}
For every $r\in R$ and every $f$ as in the forward  problem, the problem  (\ref{eq:pde})-(\ref{eq:growth}),   has exactly
one solution in the class (\ref{eq:growth}), given by
\begin{equation}\label{eq:green}
  V(s,t)=D(t)\!\int_{0}^{\infty}\!\frac{f(z)}{\sigma z\sqrt{2\pi(T-t)}}
  \exp\!\left[-\frac{\bigl(\ln\frac{s}{zD(t)}-\frac{1}{2}\sigma^{2}(T-t)\bigr)^{2}}
  {2\sigma^{2}(T-t)}\right]\ d z.
\end{equation}
For the European call, this evaluates to
\begin{equation}\label{eq:bsformula}
  V(s,t)=s\,N(d_{1})-K D(t)\,N(d_{2}),\qquad
  d_{1,2}=\frac{\ln\frac{s}{KD(t)}\pm\frac{1}{2}\sigma^{2}(T-t)}{\sigma\sqrt{T-t}}.
\end{equation}
\end{theorem}
\begin{proof}
By Lemma~\ref{lem:reduction} it suffices to solve (\ref{eq:reduced}). Put $x=\ln\xi-(1/2)\sigma^2\tau$, and define  $W(x, \tau):=U\left(\exp(x+(1/2)\sigma^2\tau) \, , \tau\right),$ from (\ref{eq:reduced}) we obtain
$ W_\tau=\frac{1}{2}\sigma^{2}W_{xx},$
the heat equation on $R$ with diffusivity $\sigma^{2}/2$ and initial data   $W(x,0)=f(e^{x})$. Its
solution is the Poisson integral with kernel
$G(\eta,\tau)=(\sigma\sqrt{2\pi\tau})^{-1}e^{-\eta^{2}/(2\sigma^{2}\tau)}:$ $
W(x,\tau)
=
\int_{-\infty}^{\infty}
G(x-\eta,\tau)f(e^\eta)\,d\eta.
$

Returning to the variables  $(\xi, \tau)$ and the function $U(\xi, \tau),$ and making the change of variables $z=e^\eta$,  we have
\[
U(\xi,\tau)
=
\int_0^\infty
\frac{f(z)}{\sigma z\sqrt{2\pi\tau}}
\exp\left[
-\frac{\left(\ln\frac{\xi}{z}-\frac12\sigma^2\tau\right)^2}
{2\sigma^2\tau}
\right]\,dz.
\]
Finally, substituting (\ref{eq:subst}) into the above formula yields (\ref{eq:green}).

For the European call, $f(z)=(z-K)^+$, by (\ref{eq:green}), we have
\[
V(s,t)
=
D(t)\int_K^\infty
\frac{z-K}{\sigma z\sqrt{2\pi(T-t)}}
\exp\left[
-\frac{
\left(
\ln\frac{s}{zD(t)}
-\frac12\sigma^2(T-t)
\right)^2
}{
2\sigma^2(T-t)
}
\right]\,dz.
\]

Splitting the integral into two integrals and making the change of variables by formula
\[
y=
\frac{
\ln\frac{s}{zD(t)}
-\frac12\sigma^2(T-t)
}{
\sigma\sqrt{T-t}
},
\]
prove validity of (\ref{eq:bsformula}).

\begin{remark}[Probabilistic form]\label{rem:prob}
Let $\mathcal{Z}$ be a standard Gaussian (normal) random variable, i.e. 
$\mathcal{Z}\sim\mathcal{N}(0,1)$, and let $E$ 
denote the expectation. Define
\[
M
=
e^{\left(
-\frac{1}{2}\sigma^2(T-t)
+\sigma\sqrt{T-t}\,\mathcal{Z}
\right)}.
\]
The normalization is chosen so that $E[M]=1$, since
$E[e^{\sigma\sqrt{T-t}\mathcal{Z}}]=e^{\sigma^2(T-t)/2}$ for
$\mathcal{Z}\sim\mathcal{N}(0,1)$ and $a=\sigma\sqrt{T-t}$.
Then $M$ is a lognormally distributed random variable satisfying
$E[M]=1$. Equation (\ref{eq:green}) can then be written as
\[
V(s,t)
=
D(t)\,E\left[
f\left(\frac{sM}{D(t)}\right)
\right].
\]
The random variable $M$ is independent of  $s$, $r$, and $K$. This
factorization will be used repeatedly below.
\end{remark}

\begin{remark}[Behavior at $s=0$]\label{rem:s0}
Formula \eqref{eq:green} holds for $s>0$ and $t<T$. At $s=0$, the integrand is undefined since $\ln\frac{s}{zD(t)}=-\infty$; however, for any fixed $z>0$, it tends to zero as $s\to0^{+}$. This does not imply that $V(s,t)\to0$. Setting $\tau=T-t$ and rewriting the exponent as
\[
\Bigl(\ln\tfrac{s}{zD(t)}-\tfrac12\sigma^{2}\tau\Bigr)^{2}
=\Bigl(\ln z-\bigl[\ln\tfrac{s}{D(t)}-\tfrac12\sigma^{2}\tau\bigr]\Bigr)^{2},
\]
we see that the kernel in \eqref{eq:green} represents the density of a lognormal random variable $Z$. Consequently,
\[
V(s,t)=D(t)\,E\bigl[f(Z)\bigr],\qquad
\ln Z\sim\mathcal{N}\Bigl(\ln\tfrac{s}{D(t)}-\tfrac12\sigma^{2}\tau,\;
\sigma^{2}\tau\Bigr),\qquad E[Z]=\frac{s}{D(t)} .
\]
As $s\to0^{+}$, the variance of $\ln Z$ remains constant, while the expected value tends to $-\infty$. Therefore, the distribution of $Z$ converges weakly to the Dirac measure $\delta_{0}$. Assume that the function $f$ is continuous at $z=0$ and has at most polynomial growth. By virtue of uniform integrability,
\[
\lim_{s\to0^{+}}V(s,t)=D(t)\,f(0),
\]
and we extend the definition of \eqref{eq:green} by continuity, setting $V(0,t):=D(t)f(0)$.
This limiting case is consistent with the financial interpretation: in the lognormal model, an asset price of zero remains zero; thus, the payoff $f(0)$ is known in advance and is simply discounted. For example, $V(0,t)=0$ for a call option with payoff function $f(z)=(z-K)^{+}$, and $V(0,t)=D(t)K$ for a put option with payoff function $f(z)=(K-z)^{+}$. These values correspond to standard boundary conditions at $s=0$. Assuming that $V(0,t)=0$ simply because the integrand vanishes at every point would be incorrect for payoff functions where $f(0)\neq0$. Finally, as $t\to T^{-}$, the kernel concentrates at the point $z=s/D(T)$; therefore, the formula presupposes the condition $t<T$.\end{remark}

The heat kernel representation implies that $W$ is smooth for
$\tau>0$. Moreover, the continuity of the heat kernel and the
growth condition on $f$ imply continuity up to $\tau=0$. Hence,
under the standard regularity result for the heat equation with
the present growth class,
\[
W\in C^{2,1}(R\times(0,T))
\cap C(R\times[0,T]),
\]
and therefore
\[
V\in C^{2,1}(Q)\cap C(\overline Q).
\]

\emph{Uniqueness.}
The difference of two solutions in the class (\ref{eq:growth})
transforms to a solution $W$ of the heat equation with
$W(\cdot,0)=0$ and
\[
|W(x,\tau)|\leq C_2e^{|x|},
\qquad
C_2=C_0\max\left(1,e^{\frac12\sigma^2T}\right).
\]
Since $e^{|x|}\leq e^{1/2}e^{x^2/2},$  $W$ belongs to the Tychonoff class $|W|\leq Ce^{ax^2}
$
for suitable constants $\bar{C},a>0$. By the uniqueness theorem in the Tychonoff class \cite[Theorem 16, p.~29]{Friedman}, we have
$W\equiv 0.$ \end{proof}

\subsection{Structural properties of option prices}

\begin{proposition}\label{prop:econ}
Let $r\in R$ and let $V$ solve the forward  problem  (\ref{eq:pde})-(\ref{eq:growth}). Then, there hold the following properties:
\begin{enumerate}
\item[(i)] \emph{Positivity and comparison:} $f\ge0\Rightarrow V\ge0$; and
      $f_1\le f_2\Rightarrow V_1\le V_2$.
      
\item[(ii)] \emph{Monotonicity and convexity:} If $f$ is nondecreasing (convex) in $s$, so is
      $V(\cdot,t)$ for every $t$.
      
\item[(iii)] \emph{Price bounds for the call:} $\bigl(s-KD(t)\bigr)^{+}\le V(s,t)\le s$, and  $\frac{\partial V}{\partial s}=N(d_1)\in(0,1)$.

\item[(iv)] \emph{Put--call parity:}
      $V^{\mathrm{call}}(s,t)-V^{\mathrm{put}}(s,t)=s-KD(t).$
\end{enumerate}
\end{proposition}

\begin{proof}
{(i)} The zero-order coefficient of the operator $L_r$ is equal to $-r \le 0$, since $r \ge 0$.
Consequently, the parabolic maximum principle is directly applicable (after the change of variables $x = \ln s$ and within the class of solutions of admissible growth), and linearity leads to a comparison principle: if $V_1(\cdot,T) \le V_2(\cdot,T)$, then $V_1 \le V_2$. (The sign condition of $r$ is a matter of technical convenience rather than necessity: for a bounded function $r$ of arbitrary sign, the substitution $V = e^{\lambda(T-t)}W$ with $\lambda \ge \sup(-r)$ reduces the problem to the case of a non-positive zero-order coefficient, so the comparison principle remains valid).

{(ii)} By Remark~\ref{rem:prob},
\[
V(s,t)=D(t)\, E\left[f\left(\frac{sM}{D(t)}\right)\right].
\]
For each fixed $M>0$, the mapping $s\mapsto f(sM/D(t))$ preserves the monotonicity and convexity of the function $f$. Since the expectation is calculated with respect to a distribution independent of $s$, these properties are preserved under averaging.

{(iii)} For the European call, $f(z)=(z-K)^+$ satisfies
$f(z)\le z$ and $f(z)\ge z-K$. Hence, by
Remark~\ref{rem:prob} and $E[M]=1$, we obtain 
\[
V(s,t)
\le
D(t) E\left[\frac{sM}{D(t)}\right]
=s,
\]
while
\[
V(s,t)
\ge
D(t) E\left[\frac{sM}{D(t)}-K\right]
=s-KD(t).
\]
Since $f\ge0$, we also have $V\ge0$, and therefore
$
(s-KD(t))^+\le V(s,t)\le s.
$
Differentiating (\ref{eq:bsformula}) with respect to $s$ and using
$
s\,n(d_1)=KD(t)\,n(d_2),
$
we obtain 
$
\partial V/\partial s=N(d_1)\in(0,1).
$

{(iv)} The difference
$
\overline{V}=V^{\mathrm{call}}-V^{\mathrm{put}}
$
satisfies (\ref{eq:pde}) and has terminal condition 
$
\overline{V}(s,T)=(s-K)^+-(K-s)^+=s-K.
$
Consider
$
P(s,t)=s-KD(t).
$
Since $D'(t)=rD(t)$, then
$
\mathcal L_rP
=
-KD'(t)+rs-r(s-KD(t))
=0,
$
and, since $D(T)=1$, then
$
P(s,T)=s-K.
$
Thus $\overline{V}$ and $P$ solve the same problem in the class
(\ref{eq:growth}). By uniqueness, we get
\[
V^{\mathrm{call}}(s,t)-V^{\mathrm{put}}(s,t)
=s-KD(t).
\]

\end{proof}

\subsection{Well-posedness: stability with respect to the coefficient}

\begin{theorem}\label{thm:directstab}
Let $r_1,r_2\in R$ with discount factors $D_1,D_2$, and let $V_1,V_2$ be the corresponding solutions to the forward problem (\ref{eq:pde})--(\ref{eq:growth}). Then, for $f(z)=(z-K)^+$ we have 
\begin{equation}\label{eq:lip}
  \Bigl|\frac{\partial V}{\partial D}\Bigr|=K\,N(d_{2})\le K,
  \qquad
  \|V_1-V_2\|_{C(\bar Q)}\le K\|D_1-D_2\|\le KT\,\|r_1-r_2\|_{C[0, T]}.
\end{equation}
Hence problem (\ref{eq:pde})--(\ref{eq:growth}) is well posed: it is uniquely solvable and its solution depends
Lipschitz-continuously on the coefficient $r(t).$
\end{theorem}

\begin{proof}
Using $V=D\, E[f(X)]$ with $X=sM/D$ and $\partial_DX=-X/D$,  we have 
\[
  \frac{\partial V}{\partial D}= E[f(X)]+D\, \bigl[f'(X)(-X/D)\bigr]
  = E\bigl[f(X)-Xf'(X)\bigr].
\]
For the call, $f(x)-xf'(x)=(x-K)^{+}-x\mathbf{1}_{\{x>K\}}=-K\mathbf{1}_{\{x>K\}}$, so
$\partial_DV=-K\,E\left[\mathbf{1}_{\{x>K\}}\right]=-K N(d_2)$, whose modulus is at most $K,$ where \(\mathbf{1}_{\{x>K\}}\) denotes the characteristic  function of the set $x>K,$ 
$$
\mathbf{1}_{\{x>K\}} =\left\{\begin{array}{l}
1, \quad x>K,\\
0, \quad x\le K.
\end{array}\right. 
$$
It follows from the preceding arguments and  $N(d_2) \in (0, 1)$  the first inequality in (\ref{eq:lip}). Finally, 
$|D_1-D_2|=|e^{-R_1}-e^{-R_2}|\le|R_1-R_2|\le\int_t^{T}|r_1-r_2|\le T\|r_1-r_2\|$, since
$|e^{-a}-e^{-b}|\le|a-b|$ for $a,b\ge0$ proves the validity of second  inequalities  of (\ref{eq:lip}). 
\end{proof}

Theorems \ref{thm:direct} and \ref{thm:directstab} establish that the three conditions for Hadamard well-posedness—existence, uniqueness, and continuous dependence—hold for problem (\ref{eq:pde})--(\ref{eq:growth}). Furthermore, Proposition \ref{prop:econ} demonstrates that the solution has a financial interpretation. Thus, the forward  problem (\ref{eq:pde})--(\ref{eq:growth}) is well-posed and consistent with the financial interpretation of the model.

\section{The inverse problem}\label{sec:inverse}

\textit{Inverse problem:}
Let $\sigma,K,T$ and an observation level $s_0>0$ be given. Given
\begin{equation}\label{eq:data}
  V(s_{0},t)=\varphi(t),\qquad t\in[0,T],
\end{equation}
find the pair $\{r,V\}$ with $r\in R$ such that $V$ solves the forward problem (\ref{eq:pde})--(\ref{eq:growth}) with
coefficient $r$ and satisfies the overdetermination (\ref{eq:data}).

Write, for $D\in(0,1]$ and $t\in[0,T)$,
\begin{equation}\label{eq:Phi}
  \Phi(D;t)=s_{0}N(d^0_{1})-KD\,N(d^0_{2}),\qquad
  d^0_{1,2}=\frac{\ln\frac{s_{0}}{KD}\pm\frac{1}{2}\sigma^{2}(T-t)}{\sigma\sqrt{T-t}} ,
\end{equation}
so that (\ref{eq:data}) reads $\Phi(D(t);t)=\varphi(t)$ for $t\in[0, T]$. 

\subsection{Uniqueness}

\begin{theorem}[Uniqueness]\label{thm:uniq}
For every $t\in[0,T)$ and every fixed  $s_{0}>0$,
\begin{equation}\label{eq:dPhi}
  \frac{\partial\Phi}{\partial D}(D;t)=-K\,N(d^0_{2})<0.
\end{equation}
Consequently $\Phi(\cdot;t)$ is strictly decreasing in $D,$ and $D(t)$ is determined uniquely by
$\varphi(t),$  and the inverse problem (\ref{eq:pde})--(\ref{eq:growth}), (\ref{eq:data})  has at most one solution in $R$.
\end{theorem}

\begin{proof}
Since $d^0_1-d^0_2=\sigma\sqrt{T-t}$ and
$d^0_1+d^0_2=2\ln\bigl(s_0/(KD)\bigr)/\bigl(\sigma\sqrt{T-t}\bigr)$,
\[
  \frac{n(d^0_1)}{n(d^0_2)}=e^{-\frac12[(d^0_1)^{2}-(d^0_2)^{2}]}
  =e^{-\frac12(d^0_1-d^0_2)(d^0_1+d^0_2)}=e^{-\ln\frac{s_0}{KD}}=\frac{KD}{s_0},
\]
that is,
\begin{equation}\label{eq:identity}
  s_0\,n(d^0_1)=KD\,n(d^0_2).
\end{equation}
Since 
$\partial_Dd^0_1=\partial_Dd^0_2=-\bigl(D\sigma\sqrt{T-t}\bigr)^{-1}$, hence
$$
\frac{\partial\Phi}{\partial D}=s_0n(d^0_1)\partial_Dd^0_1-KN(d^0_2)-KDn(d^0_2)\partial_Dd^0_2
$$$$
=\bigl[s_0n(d^0_1)-KDn(d^0_2)\bigr]\partial_Dd^0_1-KN(d^0_2)
   =-KN(d^0_2),
$$
so the bracket vanishing by (\ref{eq:identity}). Strict negativity holds because $N(d^0_2)>0$
everywhere. The monotonicity of $\Phi(\cdot;t)$ determines $D$ on $[0,T)$; continuity ensures $D(T)=1$; subsequently, $r=(\ln D)'$ is defined.
\end{proof}

\subsection{Existence, and the admissibility conditions on the data}\label{ssec:exist}

To differentiate the $\Phi(D(t);t)=\varphi(t),$ we need the partial derivative of $\Phi$ with respect to its second argument ($D(t)$ is fixed).   By (\ref{eq:identity}) and $d_1^0-d_2^0=\sigma \sqrt{T-t}$, we have 
\begin{equation}\label{eq:theta}
  \frac{\partial\Phi}{\partial t}(D;t)=KDn(d_2)\,\frac{\partial}{\partial t}(d^0_1-d^0_2)=-\,\frac{s_{0}\sigma\,n(d_{1})}{2\sqrt{T-t}}
  \;=:\;-\Theta_{0}(D;t)\ <\ 0 ,
\end{equation}
where $\Theta_0(D;t)>0$ is the time derivative of $\Phi$ for a fixed $D$. This is a fundamental quantity that is part of the exact conditions on the data. 

\begin{theorem}[Solvability]\label{thm:exis} 
Let $s_0>K$ and let $\varphi(t)$ be given. The inverse problem (\ref{eq:pde})--(\ref{eq:growth}), (\ref{eq:data}) has a solution $r\in R$ if and only if
\begin{enumerate}
  \item[\textup{(i)}] $\varphi\in C^1[0,T]$ and $\varphi(T)=s_0-K$;
  \item[\textup{(ii)}]  $\Phi(1;t)\le\varphi(t)<s_0$ for all $t\in[0,T)$;
  \item[\textup{(iii)}]   $\hat{D}\in(0,1]$ is the unique root of $\Phi(\hat{D}(t); t)=\varphi(t)$ and $\hat{d}_2=d_2^0\big|_{D=\hat{D}(t)}$,
  \[
    -\Theta_0(\hat{D}; t)-\bar{r}\,K\hat{D}\,N(\hat{d}_2)\;\le\;\varphi'(t)\;\le\;-\Theta_0(\hat{D}; t),\qquad t\in[0,T).
  \]
\end{enumerate}
In that case the solution is unique, $\hat{D}\in C^1[0,T]$ is its discount factor, $r=\hat{D}'/\hat{D}$, and $r(T)=-\varphi'(T)/K$.
\end{theorem}  

\begin{proof}

\noindent\textbf{Necessity.}

\emph{(i).}
Let $r\in R$ solve the inverse problem (\ref{eq:pde})--(\ref{eq:growth}), (\ref{eq:data})  and let $D$ be its discount factor defined by (\ref{eq:discount}). Then $D\in C^1[0,T]$, $D'=rD$, $D(T)=1$ and $e^{-\bar rT}\le D\le1$. By Theorem~\ref{thm:direct}, we have 
\[  \varphi(t)\in C^1[0, T),\qquad \varphi(T)=V(s_0,T)=(s_0-K)^+=s_0-K,
\]
the last equality is a consequence of $s_0>K$.

We have  to study $t\to T^-$. Let $\tau=T-t$ and $a_0=\ln(s_0/K)>0$. For
$D\in(0,1]$ we get $\ln\frac{s_0}{KD}\ge a_0$, hence
\begin{equation}\label{eq:m-tau}
  d_1^0\ge d_2^0\ge m(\tau):=\frac{a_0}{\sigma\sqrt\tau}-\frac{\sigma\sqrt\tau}{2},
  \qquad m(\tau)^2\ge\frac{a_0^2}{\sigma^2\tau}-a_0 .
\end{equation}
Since $1-N$ and $n$ ( $n$ denotes the  normal density and $N$   is  its  distribution function) decrease on $[0,\infty)$, \eqref{eq:m-tau} gives, for small
$\tau$ and all $D\in(0,1]$,
\begin{align}
  \bigl|\Phi(D;t)-(s_0-KD)\bigr|
  &=s_0\bigl(1-N(d_1^0)\bigr)+KD\bigl(1-N(d_2^0)\bigr)
   \le(s_0+K)\bigl(1-N(m(\tau))\bigr),\label{eq:Phi-est}\\
  0<\Theta_0(D;t)
  &\le\frac{s_0\sigma}{2\sqrt\tau}\,n\bigl(m(\tau)\bigr)
   \le\frac{s_0\sigma e^{a_0/2}}{2\sqrt{2\pi}}\cdot\frac{e^{-a_0^2/(2\sigma^2\tau)}}{\sqrt\tau}.
   \label{eq:Theta-est}
\end{align}
The right-hand sides of \eqref{eq:Phi-est}, \eqref{eq:Theta-est} do not depend on
$D$ and tend to $0$. Hence, uniformly in $D\in(0,1]$,
\begin{equation}\label{eq:expiry}
  \Phi(D;t)\to s_0-KD,\qquad N(d_2^0)\to1,\qquad \Theta_0(D;t)\to0 \,\,\, \text{as} \,\,\, 
 t\to T^-.
\end{equation}
By \eqref{eq:theta}, \eqref{eq:expiry} and the continuity of $r$ and $D$,
$\varphi'(t)\to-Kr(T)$ as $t\to T^-$. By the mean value theorem,
$\frac{\varphi(T)-\varphi(t)}{T-t}=\varphi'(\theta_t)$ with $\theta_t\in(t,T)$,
so the left derivative $\varphi'(T)$ exists and equals $-Kr(T)$. Thus
$\varphi\in C^1[0,T]$, which completes the  proof of (i) together with $r(T)=-\varphi'(T)/K$.

\emph{(ii).} Fix $t\in[0, T)$. As $D\to0^+$ we have $\ln\frac{s_0}{KD}\to+\infty$, hence $d_{1,2}^0\to+\infty$, $N(d_{1,2}^0)\to1$ and $\Phi(D;t)\to s_0$. Since $\Phi(\cdot;t)$ is strictly decreasing, $\Phi(1;t)\le\Phi(D;t)<s_0$ for every $D\in(0,1]$. Taking $D=D(t)\in(0,1]$ gives $\Phi(1;t)\le\varphi(t)<s_0$.

\emph{(iii).} By strict monotonicity, $D(t)$ is the unique root of $\Phi(\cdot;t)=\varphi(t)$, i.e.\ $D=\hat{D}$ on $[0,T)$. By the chain rule, \eqref{eq:theta} and $D'=rD$, we have 
\begin{equation}\label{star}
  \varphi'(t)=\partial_D\Phi\,D'(t)+\partial_t\Phi
  =-KN(\hat{d}_2)\,r(t)\,\hat{D}(t)-\Theta_0(\hat{D}; t),\qquad t\in [0, T) .
\end{equation}
Since $0\le r\le\bar r$, this yields \emph{(iii).}

\medskip
\noindent\textbf{Sufficiency.}
Assume that conditions (i)--(iii) are hold.

\smallskip
\emph{Step 1 (pointwise root).} Fix $t\in[0,T)$. As shown above, $\Phi(\cdot;t)$ is continuous and strictly decreasing on $(0,\infty)$ with $\Phi(D;t)\to s_0$ as $D\to0^+$; therefore it maps $(0,1]$ bijectively onto $[\Phi(1;t),s_0)$. By (ii) there is a unique $\hat{D}(t)\in(0,1]$ with $\Phi(\hat{D}(t);t)=\varphi(t)$, and it is also the unique root in $(0, \infty)$.

\smallskip
\emph{Step 2 ($\hat{D} \in C^1[0,T)$).} Extend $\varphi$ to a $C^1$ function on $(-\varepsilon,T]$ (e.g.\ linearly) and set $F(D,t)=\Phi(D;t)-\varphi(t)$. Then $F$ is $C^1$ on $(0,\infty)\times(-\varepsilon,T)$ and $\partial_DF=-KN(d_2^0)\neq0$. Fix $t_0\in[0,T)$. The implicit function theorem gives a $C^1$-function $g$ in a neighborhood of $t_0$ for which $F(g(t),t)=0$ and $g(t_0)=\hat{D}(t_0)$. By the global uniqueness in Step~1, $g=\hat{D}$ near $t_0$. Consequently,  $\hat{D}\in C^1[0,T)$ and, by \eqref{star}, we have 
\begin{equation}\label{Dprime}
  \hat{D}'(t)=\frac{\varphi'(t)-\partial_t\Phi}{\partial_D\Phi}
  =-\frac{\Theta_0(\hat{D}; t)+\varphi'(t)}{KN(\hat{d}_2)} .
\end{equation}

\smallskip
\emph{Step 3 (rate bounds).} The right inequality in (iii) gives $\Theta_0+\varphi'\le0$, hence $\hat{D}'\ge0$. The left inequality gives $\Theta_0+\varphi'\ge-\bar rK\hat{D} N(\hat{d}_2)$, then $\hat{D}'\le\bar r\hat{D}$. Therefore $r:=\hat{D}'/\hat{D}$ is continuous on $[0,T)$ and $0\le r\le\bar r.$ 

\smallskip
\emph{Step 4 (the endpoint $t=T$).} Since $\hat{D}$ is nondecreasing and bounded by $1$, the limit $L=\lim_{t\to T^-}\hat{D}(t)$ exists and $L\ge\hat{D}(0)>0$. By \eqref{eq:expiry}, we obtain 
\[
  \varphi(t)=\Phi(\hat{D}(t);t)
  =\bigl[\Phi(\hat{D}(t);t)-(s_0-K\hat{D}(t))\bigr]+s_0-K\hat{D}(t)\;\longrightarrow\;s_0-KL .
\]
By continuity of $\varphi$ and (i), $s_0-K=s_0-KL$, i.e.\ $L=1$. Setting $\hat{D}(T)=1$ we get $\hat{D}\in C[0,T]$. Next, by \eqref{eq:expiry}, \eqref{Dprime} and (i), $\hat{D}'(t)\to-\varphi'(T)/K$ as $t\to T^-$. The mean value theorem shows that the left derivative $\hat{D}'(T)$ exists and equals this limit, so $\hat{D}\in C^1[0,T]$. Hence $r=\hat{D}'/\hat{D}\in C[0,T]$ with $r(T)=-\varphi'(T)/K$, and the bounds $0\le r\le\bar r$ extend to $t=T$ by continuity. Thus $r\in R$.

\smallskip
\emph{Step 5 ($r$ solves the problem).} Since $(\ln\hat{D})'=r$ and $\hat{D}(T)=1$,
\[
  \hat{D}(t)=\exp\Bigl(-\int_t^T r(\alpha)\,d\alpha\Bigr),
\]
so $\hat{D}$ is exactly  the discount factor (\ref{eq:discount}) of $r$. Let $V$ be the solution of the forward problem given by Theorem~\ref{thm:direct} for this $r$. By (\ref{eq:bsformula}), $V(s_0,t)=\Phi(\hat{D}(t);t)=\varphi(t)$ for $t<T$, and $V(s_0,T)=(s_0-K)^+=\varphi(T)$. Hence,  $\{r,V\}$ satisfies the  problem (\ref{eq:pde})--(\ref{eq:growth}), (\ref{eq:data}).

\smallskip
Uniqueness follows from Theorem~\ref{thm:uniq}; equivalently, by the necessity part, the discount factor of  solution must coincide with the root $\hat{D}$.

\end{proof}

\begin{remark}
The $s_0>K$ hypothesis is only exploited through $a_0=\ln(s_0/K)>0$ in \eqref{eq:m-tau}. This is what forces $\Theta_0\to0$ and $N(d_2^0)\to1$ at expiration, and this is what allows the final value $\varphi(T)=s_0-K$ to fix $\hat{D}(T)=1$. For $s_0\le K$, the final value $(s_0-K)^+=0$ carries no information about $D(T)$ and $N(d_2^0)\not\to1$, which is consistent with the requirement that the observed contract be in the money.

\end{remark}

\begin{corollary}[Reconstruction formula]\label{cor:reconstruct}
Under the conditions of Theorem~\ref{thm:exis}, we have 
\begin{equation}\label{eq:recon}
  r(t)=-\,\frac{1}{\hat D(t)}\cdot\frac{\Theta_{0}(\hat D;t)+\varphi'(t)}{K\,N(\hat d_{2})}
  =-\,\frac{1}{\hat D(t)}\cdot
  \frac{\frac{s_{0}\sigma\,n(\hat d_{1})}{2\sqrt{T-t}}+\varphi'(t)}{K\,N(\hat d_{2})} ,
\end{equation}
where $\hat D(t)$ solves $\Phi(\hat D;t)=\varphi(t)$ and $\hat d_{1,2}$ are evaluated at
$\hat D$.
\end{corollary}

\subsection{Asymptotic conditioning of the inversion as $t\rightarrow T^-$}
\label{sec:cond}

The first stage of the reconstruction consists of solving the equation $\Phi(\hat D;t)=\varphi(t)$ for $\hat D(t)$. If the observed price contains an error $\delta\varphi$, then a first-order expansion of the function $\Phi$ with respect to the variable $D$ yields
$|\delta D(t)|\approx\kappa(t)\,|\delta\varphi(t)|$, where
\[
\kappa(t) := \big|\partial_D\Phi(D(t);t)\big|^{-1} = \frac{1}{K\,N(d_2)}
\]
is the local amplification factor (condition number) of the first stage; here, we utilized the relation $\partial_D\Phi=-KN(d_2)$ from Theorem \ref{thm:uniq}. Since $N(d_2)$ represents the risk-neutral probability of option exercise, the value of $\kappa$ is close to its optimal value of $1/K$ when the probability of exercise is high, and it takes on large values when exercise is unlikely;
in the latter case, the premium carries little information about the value of $D$.

Denote  
\[
  R_0(t):=-\ln D(t)=\int_t^T r(u)\,du ,
\]
so that $\ln\bigl(s_0/(KD(t))\bigr)=a_0+R_0(t)$ ($a_0=\ln(s_0/K)$ is  as in Subsection~\ref{ssec:exist}). Assume $r\in C[0,T]$ and set
\[
  M:=\max_{[0,T]}r(t),\qquad C_1:=\frac{M+\sigma^2/2}{\sigma}.
\]
Then $|R_0(t)|\le M\tau$, $\tau=T-t$ and $R_0(t)/\tau\to r(T)$ as $t\to T^-$ by continuity of $r$.
Then, $|R_0(t)|\le M\tau$ and $R_0(t)/\tau\to r(T)$ as $t\to T^-$.

\begin{theorem}[Conditioning of Pointwise Inversion]\label{thm:cond}
Let $r\in C[0,T]$ and let
$\kappa(t)=\bigl|\partial_D\Phi\bigr|^{-1}=\bigl(KN(d_{2})\bigr)^{-1}$ be the local gain of the first step, where $d_2$ is evaluated at $D(t)$.

\begin{enumerate}
\item[\textup{(i)}] As $t\to T^{-}$,
\begin{equation}\label{eq:kappalim}
\kappa(t)
\begin{cases}
\to 1/K, & s_0 > K, \\[4pt]
\to 2/K, & s_0 = K, \\[4pt]
= \dfrac{1}{K}\exp\!\left[\dfrac{\ln^2(s_0/K)}{2\sigma^2(T-t)}(1+o(1))\right] \to \infty, & s_0 < K.
\end{cases}
\end{equation}
\item[\textup{(ii)}] $\sup_{t\in[0,T)}\kappa(t)<\infty$ if and only if
$s_0\ge K$. 

\end{enumerate}
Therefore, strong  uniform stability of the first step holds if and only if
$s_{0}>K$: the out-the-money observation makes the inverse problem
exponentially ill-conditioned near maturity, in addition to the differentiating
instability of the section~\ref{sec:illposed}.
\end{theorem}

\begin{proof} \textup{(i)}
 Since $\ln\bigl(s_0/(KD)\bigr)=a_0+R_0(t)$, we have
\begin{equation}\label{eq:d2split} 
  d_2=\frac{a_0}{\sigma\sqrt\tau}+\varepsilon(\tau),\qquad
  \varepsilon(\tau):=\frac{R_0(T-\tau)-\tfrac12\sigma^2\tau}{\sigma\sqrt\tau},\qquad
  |\varepsilon(\tau)|\le C_1\sqrt\tau,
\end{equation}
where the last estimate  follows from $|R_0-\tfrac12\sigma^2\tau|\le(M+\tfrac12\sigma^2)\tau$.
We also use the classical Mills-ratio inequalities 
(see \cite[Ch.~VII, Lemma~2]{Feller1968}):
\begin{equation}\label{eq:mills}
  \Bigl(\frac1y-\frac1{y^3}\Bigr)n(y)\;<\;1-N(y)\;<\;\frac{n(y)}{y}, \quad \text{for} \,\,
   y>0 .
\end{equation}

\smallskip
\noindent\textbf{Case $s_0>K$ ($a_0>0$).}
By \eqref{eq:d2split}, $d_2\ge a_0/(\sigma\sqrt\tau)-C_1\sqrt\tau\ge a_0/(2\sigma\sqrt\tau)$
for $\tau\le a_0/(2\sigma C_1)$, so $d_2\to+\infty$ and $N(d_2)\to1$, i.e.\
$\kappa\to1/K$. Indeed, since $d_2\ge a_0/(2\sigma\sqrt\tau)>0$ for $\tau\le a_0/(2\sigma C_1)$
and $N$ increases with $N(0)=\frac12$, we have $N(d_2)\ge\frac12$; This,
the right-hand inequality in \eqref{eq:mills} and the monotonicity of $n$ on
$(0,\infty)$ yield
\[
0\le\kappa(t)-\frac1K=\frac{1-N(d_2)}{KN(d_2)}\le\frac{2\,n(d_2)}{K\,d_2}
\le\frac{4\sigma\sqrt\tau}{\sqrt{2\pi}\,KL}\,
\exp\Bigl(-\frac{a_0^2}{8\sigma^2\tau}\Bigr),
\]
therefore, convergence occurs exponentially fast.

\smallskip
\noindent\textbf{Case $s_0=K$ ($a_0=0$).}
Now $d_2=\varepsilon(\tau)$ and $|d_2|\le C_1\sqrt\tau\to0$. Since $N$ is Lipschitz continuous with constant $n(0)=1/\sqrt{2\pi}$,
$|N(d_2)-\frac12|\le C_1\sqrt\tau/\sqrt{2\pi}\to0$, consequently   $\kappa\to2/K$, with
an error of order $(T-t)^{1/2}$.

\smallskip
\noindent\textbf{Case $s_0<K$ ($a_0<0$).}
Put
\[
  c=\frac{|a_0|}{\sigma},\qquad y=-d_2,\qquad
  \tau_0=\min\Bigl\{T,\ \frac{c}{2C_1},\ \frac{c^2}{8}\Bigr\}.
\]
 By \eqref{eq:d2split}, we have $y=c/\sqrt\tau-\varepsilon$ with
$|\varepsilon|\le C_1\sqrt\tau\le c/(2\sqrt\tau)$ for $\tau\le c/(2C_1)$. Hence,
for $0<\tau\le\tau_0$,
\begin{equation}\label{eq:ybounds}
  \frac{c}{2\sqrt\tau}\le y\le\frac{3c}{2\sqrt\tau},\qquad y\ge\sqrt2 .
\end{equation}
 Using  symmetry, $N(d_2)=1-N(y)$, and 
\eqref{eq:mills}  we obtain $N(d_2)=\theta\,n(y)/y$ with $\theta\in[1-y^{-2},1]\subset[\frac12,1]$.
Thus
\begin{equation}\label{eq:logN}
  \ln N(d_2)=-\frac{y^2}{2}-\ln y-\tfrac12\ln(2\pi)+\ln\theta .
\end{equation}
 From $y=c/\sqrt\tau-\varepsilon$, we have 
\[
  \frac{y^2}{2}=\frac{c^2}{2\tau}-\frac{c\,\varepsilon}{\sqrt\tau}+\frac{\varepsilon^2}{2},
  \qquad\Bigl|\frac{c\,\varepsilon}{\sqrt\tau}\Bigr|\le cC_1,\qquad
  0\le\frac{\varepsilon^2}{2}\le\frac{C_1^2T}{2}.
\]
Using  \eqref{eq:ybounds}, we get $y\sqrt\tau/c\in[\frac12,\frac32]$, so
$\ln y = \ln c - \frac{1}{2}\ln\tau + \eta$ with $|\eta|\le\ln2$; and $|\ln\theta|\le\ln2$.
Inserting the  previous expressions  into \eqref{eq:logN},
\[
  \ln N(d_2)=-\frac{c^2}{2\tau}+\rho(\tau),\qquad
  |\rho(\tau)|\le A+\tfrac12|\ln\tau|,
\]
where $A:=cC_1+\frac12C_1^2T+|\ln c|+2\ln2+\frac12\ln(2\pi)$.
Since $\tau|\ln\tau|\to0$, we have $\tau\rho(\tau)\to0$, hence
$-\ln N(d_2)=\frac{c^2}{2\tau}\bigl(1+o(1)\bigr)$. With
$c^2=\ln^2(s_0/K)/\sigma^2$ and $\kappa=K^{-1}e^{-\ln N(d_2)}$, this is the third
line of \eqref{eq:kappalim}. Moreover, for $T-t\le\min\{\tau_0,1\}$,
\begin{equation}\label{eq:kappalower}
  \kappa(t)\ge\frac{e^{-A}}{K}\,\sqrt{T-t}\,
  \exp\!\left[\frac{\ln^2(s_0/K)}{2\sigma^2(T-t)}\right]\longrightarrow\infty .
\end{equation}

\smallskip
\noindent\textbf{(ii)}
On $[0,T)$, $d_2$ is continuous in $t$ and $N(d_2)\in(0,1)$, so $\kappa$ is continuous and bounded on every $[0,T-\delta]$. Consequently,
$\sup_{[0,T)}\kappa<\infty$ if and only if $\kappa$ remains bounded as $t\to T^-$, which from (i) and \eqref{eq:kappalower} holds if and only if $s_0\ge K$.

If $s_0>K$, we choose $\delta>0$ with $a_0^{\delta}:=\ln\bigl((s_0-\delta)/K\bigr)>0$. For every point $s$ with $|s-s_0|\le\delta$,
\[
d_2(s)\ge\frac{a_0^{\delta}-(M+\sigma^2/2)\tau}{\sigma\sqrt\tau}\ge0
\qquad\text{for }\tau\le\tau_2:=\frac{a_0^{\delta}}{M+\sigma^2/2},
\]
so that $\kappa\le2/K$ there, while on the compact set
$\{T-t\ge\tau_2,\ |s-s_0|\le\delta\}$ the continuous function $N(d_2)$ is bounded below from zero. Thus, $\kappa$ is bounded uniformly in $(t,s)$. Conversely, if $s_0\le K$, then every neighborhood of $s_0$ contains some $s<K$ for which $\kappa$ is not bounded by the condition \eqref{eq:kappalower}.
\end{proof}

\section{Ill-posedness and conditional stability}\label{sec:illposed}

\subsection{The problem is unstable}

\begin{proposition}[Instability]\label{prop:unstable}
Fix $r_{0}\in R$ with $\min r_{0}>0$ and $\max r_{0}<\bar r$, and let $\varphi_{0}$ be its
data. For small $\eta>0$ and $\omega>0$, define
\[
r_{\omega}(t)=r_{0}(t)+\eta\cos\bigl(\omega(T-t)\bigr).
\]
Then $r_{\omega}\in R$, and  $\|r_{\omega}-r_{0}\|=\eta$ does not depend on $\omega.$ However
$$\|\varphi_\omega - \varphi_0\|_{C[0,T]} \le \frac{K\eta}{\omega} \xrightarrow[\omega \to \infty]{} 0.$$
Therefore, the inverse mapping $\varphi\rightarrow r$ is unbounded, and the inverse problem (\ref{eq:pde})--(\ref{eq:growth}), (\ref{eq:data}) is ill-posed in the Hadamard sense.
\end{proposition}

\begin{proof}
Integrating, $R_\omega(t)=R_0(t)+\tfrac{\eta}{\omega}\sin\bigl(\omega(T-t)\bigr)$, so that
$\|R_{\omega}-R_0\|\le\eta/\omega$ and, as in Theorem~\ref{thm:directstab},
$\|D_\omega-D_0\|\le\eta/\omega$ and $\|\varphi_\omega-\varphi_0\|\le K\eta/\omega$.
The admissibility of $r_\omega$ holds as soon as
$\eta<\min(\min r_0,\ \bar r-\max r_0)$.
\end{proof}

The mechanism is transparent from Corollary~\ref{cor:reconstruct}: reconstruction contains
$\varphi'$. The inverse problem loses exactly one derivative—no more, because the first
step (the inversion of $\Phi$) is Lipschitz continuous, and no less, because the second step is
differentiation. This is the mildest form of ill-posedness that the coefficient identification problem can have, and it is a direct consequence of Lemma~\ref{lem:reduction}.

\subsection{Conditional stability}

Proposition~\ref{prop:unstable}  shows that the inverse mapping $\varphi \rightarrow r$ is
unbounded on the set  $R$. Stability is restored thanks to an {\it  a priori} estimate of the modulus of continuity of the coefficient. For $M_0>0,$ we introduce the class
\begin{equation}\label{eq:RM}
  R_{M_0}=\bigl\{\,r\in R:\ |r(t)-r(t')|\le M_0|t-t'|\ \ \text{for all } t,t'\in[0,T]\,\bigr\}.
\end{equation}
 The functions in $R_{M_0}$ are uniformly bounded ($0 \le r \le \bar r$) and equicontinuous; consequently, the set $R_M$ is closed and, by the Arzelà–Ascoli theorem, compact in $C[0, T]$.

Let the quantity $d_2^0(D;t)$ be defined by relation \eqref{eq:Phi} for $t\in[0,T)$ and $D\in(0,1]$; let us set
\[
\mu:=\inf\bigl\{N\bigl(d_2^0(D;t)\bigr):\ t\in[0,T),\ D\in[e^{-\bar rT},1]\bigr\}.
\]
Since $\partial_D d_2^0(D;t)=-\bigl(D\sigma\sqrt{T-t}\,\bigr)^{-1}<0$, the infimum with respect to $D$ is attained at $D=1$, where $d_2^0(1;t)=m(T-t)$ with $m(\tau)=a_0/(\sigma\sqrt\tau)-\sigma\sqrt\tau/2$ and $a_0=\ln(s_0/K)$; see \eqref{eq:m-tau}. For $s_0\ge K$, the function $m$ is decreasing on the interval $(0,T]$, so the infimum with respect to $t$ is attained at $t=0$. Consequently, the quantity $\mu$ is given by the explicit formula
\begin{equation}\label{eq:mu}
\mu=N\!\left(\frac{\ln(s_0/K)-\tfrac12\sigma^2T}{\sigma\sqrt T}\right)>0 ,
\qquad s_0\ge K .
\end{equation}
Note that $\mu$ represents the probability $N(d_2)$ in the Black-Scholes model with a zero interest rate at time $t=0$; it depends only on the parameters $s_0, K, \sigma, T$.

Next we use the following finite-interval version of the Landau--Kolmogorov inequality

\begin{lemma}\label{lem:landau}
Let $g\in C^1[0,T]$ and let $g'$ be Lipschitz continuous with constant $L_0$. Then,  for
every $\ell\in(0,T]$
\begin{equation}\label{eq:landau}
  \|g'\|\le\frac{2}{\ell}\,\|g\|+\frac{L_0\ell}{2},
  \qquad\text{and hence}\qquad
  \|g'\|\le 2\sqrt{L_0\,\|g\|}+\frac{2}{T}\,\|g\|, 
\end{equation} where $\|\cdot\|$ denotes the norm of $C[0,T]$.
\end{lemma}

\begin{proof}
Fix $t\in[0,T]$ and $\ell\in(0,T]$. Choose $p,q\ge0$ with $p+q=\ell$ and
$[t-p,t+q]\subset[0,T]$ (this is possible because $\ell\le T$). Since
$|g'(t+h)-g'(t)|\le L_0|h|$,
\[
  g(t+q)=g(t)+q\,g'(t)+\rho_+,\qquad g(t-p)=g(t)-p\,g'(t)+\rho_-,
  \qquad |\rho_+|\le\tfrac{L_0}{2}q^2,\ \ |\rho_-|\le\tfrac{L_0}{2}p^2 .
\]
By subtracting, we get  $\ell\,g'(t)=g(t+q)-g(t-p)-\rho_++\rho_-$, whence
\[
  |g'(t)|\le\frac{2\|g\|}{\ell}+\frac{L_0(p^2+q^2)}{2\ell}\le\frac{2\|g\|}{\ell}+\frac{L_0\ell}{2},
\]
because $p^2+q^2\le(p+q)^2=\ell^2$. This proves the fulfillment of the  first inequality in
\eqref{eq:landau}.

The right-hand side attains its minimum at $\ell_*=2\sqrt{\|g\|/L_0}$, where it equals $2\sqrt{L_0\|g\|}$. If $\ell_*\le T$, the second inequality holds. If $\ell_*>T$, we set $\ell=T$; then $T^2L_0<4\|g\|$, whence $L_0T/2<2\|g\|/T$, and consequently $\|g'\|\le 2\|g\|/T+L_0T/2\le 2\|g\|/T+2\sqrt{L_0\|g\|}$, since
the condition $T\sqrt L_0<2\sqrt{\|g\|}$ implies that $LT/2=\sqrt L_0\,(T\sqrt L_0)/2<\sqrt{L_0\|g\|}$.
\end{proof}

\begin{theorem}[H\"older-$\tfrac12$ conditional stability]\label{thm:hoelder}
Let $s_0\ge K$, let $\mu$ be defined by formula \eqref{eq:mu}, and let $r_1,r_2\in R_{M_0}$. Let $\varphi_i(t)=V_i(s_0,t)$ ($i=1,2$) denote the data \eqref{eq:data} generated by the elements $r_i$ with the same values of $s_0$, $K$, and $\sigma$, and let $\delta=\|\varphi_1-\varphi_2\|$. Then, 
\begin{equation}\label{eq:31}
  \|r_1-r_2\|\le 2\sqrt{2M_0}\left(\frac{e^{\bar rT}}{K\mu}\right)^{1/2}\delta^{1/2}
  +\frac{2e^{\bar rT}}{TK\mu}\,\delta. 
\end{equation}
In particular, $\|r_1-r_2\|=O(\delta^{1/2})$ as $\delta\to0$, uniformly on $R_M$.
\end{theorem}

\begin{proof}
 Let $D_1, D_2$ be the discount factors \eqref{eq:discount} corresponding to $r_1, r_2$; according to \eqref{eq:Dprops}, $D_i(t)\in[e^{-\bar rT},1]$. For $t\in[0,T)$, we have $\varphi_i(t)=\Phi(D_i(t);t)$; then the mean value theorem implies that for some $\theta(t)$ lying between $D_1(t)$ and $D_2(t)$, the following inequality holds:
\[
|\varphi_1(t)-\varphi_2(t)|=K\,N\bigl(d_2^0(\theta(t);t)\bigr)\,|D_1(t)-D_2(t)|
\ge K\mu\,|D_1(t)-D_2(t)| .
\]
At $t=T$ both sides vanish, since $D_1(T)=D_2(T)=1$. Hence
$\|D_1-D_2\|\le\delta/(K\mu)$.

Let $g=\ln D_1-\ln D_2$. Since
$|\ln a-\ln b|\le|a-b|/\min\{a,b\}$ and $D_i\ge e^{-\bar rT}$, we have
\[
\|g\|\le e^{\bar rT}\|D_1-D_2\|\le\frac{e^{\bar rT}\delta}{K\mu}=:\varepsilon .
\]
Furthermore, by virtue of \eqref{eq:Dprops}, we have $(\ln D_i)'=r_i$; therefore  $g\in C^1[0,T]$ and $g'=r_1-r_2$, with $g'$ satisfying the Lipschitz condition with a constant $L_0\le 2M$.

 By Lemma~\ref{lem:landau} with $L_0=2M_0$ and
$\|g\|\le\varepsilon$, we have 
\[
  \|r_1-r_2\|=\|g'\|\le 2\sqrt{2M\varepsilon}+\frac{2\varepsilon}{T},
\]
which is \eqref{eq:31}.
\end{proof}

\begin{remark}
For small $\delta$, the first term in \eqref{eq:31} dominates; the linear term becomes significant only when $\delta \rightarrow 2MT^2K\mu\,e^{-\bar rT}$. The condition $s_0 \ge K$ is taken into account only via \eqref{eq:mu}: if $s_0 < K$, the quantity $m(\tau)$ tends to $-\infty$ as $\tau \rightarrow 0^+$, so $\mu=0$ and relation \eqref{eq:31} ceases to hold, which is consistent with Theorem~\ref{thm:cond}. Note that Theorem~\ref{thm:exis} requires the strict inequality $s_0 > K$ to guarantee $D(T) = 1$ from the terminal data $\varphi(T) = s_0 - K$ and the existence of $\varphi'(T)$. Here, in Theorem~\ref{thm:hoelder}, the coefficients $r_1, r_2 \in R_{M_0}$ are already given (so $D_1(T) = D_2(T) = 1$ automatically), and the stability estimate only needs $N(d_2^0)$ to be bounded away from zero, which holds for $s_0 \ge K$.
\end{remark}

\begin{proposition}\label{prop:sharp}
The exponent $\tfrac12$ in \eqref{eq:31} cannot be improved on the set $R_{M_0}$. More precisely, let $r_0\in R_{M_{0}/2}$ with $\min r_0>0$ and $\max r_0<\bar r$. Then for any sufficiently small $\eta>0$, there exists $r_\eta\in R_{M_0}$ such that
\[
\|r_\eta-r_0\|=\eta
\qquad\text{and}\qquad
\|r_\eta-r_0\|\ge\Bigl(\frac{M}{2K}\Bigr)^{1/2}\delta_\eta^{1/2},
\qquad \delta_\eta:=\|\varphi_\eta-\varphi_0\| .
\]
Consequently, a uniform estimate of the form $\|r_1-r_2\|\le C\delta^{\alpha}$ with $\alpha>\tfrac12$ cannot hold on the set $R_{M_0}$.
\end{proposition}

\begin{proof}
Let $0<\eta<\min\{\min r_0,\ \bar r-\max r_0\}$, $\omega=M_0/(2\eta)$ and
$r_\eta(t)=r_0(t)+\eta\cos\bigl(\omega(T-t)\bigr)$. Then $0\le r_\eta\le\bar r$,
$\|r_\eta-r_0\|=\eta$, and the Lipschitz constant of $r_\eta$ does not exceed
$M_0/2+\eta\omega=M_0$, so $r_\eta\in R_{M_0}$. Then, by Proposition~\ref{prop:unstable}, we obtain 
$\delta_\eta\le K\eta/\omega=2K\eta^2/M_0$, i.e.
$\eta\ge\bigl(M_0\delta_\eta/(2K)\bigr)^{1/2}$.
\end{proof}

\section{Inadmissible and Degenerate Data}\label{sec:degenerate}

Two negative results limit the possibilities for the formulation of problems. Both are consequences of Lemma~\ref{lem:reduction}, and both are frequently overlooked.

\begin{theorem}[An instantaneous snapshot determines  one number]\label{thm:snapshot}
Fix $t_{0}\in[0,T)$ and assume that  data are given as $V(s,t_{0})=\psi(s)$ for all $s>0$—that is, the entire price profile at a single moment in time is known. Then the set of coefficients from $R$ consistent with $\psi$ takes the form
\[
\Bigl\{\,r\in R:\ \int_{t_{0}}^{T}r(\alpha)\, d\alpha=c\,\Bigr\},
\qquad c=-\ln D(t_{0}),
\]
and is infinite-dimensional. In particular, the function $r$ remains completely arbitrary on the interval $[0,t_{0})$, and no increase in resolution regarding strikes or spot prices at a single moment in time allows the uncertainty to be reduced below the level of a single real parameter.
\end{theorem}

\begin{proof}
According to Lemma~\ref{lem:reduction}, $V(s,t_0)=D(t_0)\,U\bigl(s/D(t_0),\,T-t_0\bigr)$, where the function $U$ does not depend on $r$. Thus, the entire function $s\mapsto V(s,t_0)$ is determined by a one number $D(t_0)$, which—by virtue of the strict monotonicity property from Theorem~\ref{thm:uniq} is uniquely determined by the value of $\psi$ at any point. In contrast, any function $r\in R$ with such a value of the integral $\int_{t_0}^{T}r(\alpha)d\alpha$ exactly reproduces $\psi$.
\end{proof} 

\begin{theorem}[Causality of observations]\label{thm:causal}
Let $0<t_{1}<T$, and assume that the data (\ref{eq:data}) are available only for $t\in[t_{1},T]$. Then the function $r$ is uniquely determined on the interval $[t_{1},T]$ and remains completely undetermined on $[0,t_{1})$: for any function $\rho\in C[0,t_{1}]$ satisfying the conditions $0\le\rho\le\bar r$ and $\rho(t_{1})=r(t_{1})$, the ``spliced'' coefficient exactly reproduces the original data.
\end{theorem}

\begin{proof}
For $t\ge t_1$, the expression $D(t)=\exp\bigl(-\int_t^{T}r(\alpha)d\alpha\bigr)$ depends only on the values of $r$ on the interval $[t_1,T]$; we apply Theorem~\ref{thm:uniq} to this interval. Changing $r$ on $[0,t_1)$ alters $D$ only on that segment, and consequently alters $\varphi$ only on that segment as well. \end{proof}

Thus, inverse problem~(\ref{eq:pde})--(\ref{eq:growth}), (\ref{eq:data}) is a Volterra-type problem oriented backwards in time: information propagates from the maturity time to the present, but never in the reverse direction. From a practical standpoint, the observation window must cover the entire interval over which the function $r$ is sought; moreover, truncating the record at either end leads to vastly different consequences: truncation near $T$ makes it impossible to satisfy the terminal normalization condition $D(T)=1$, whereas truncation near $0$ merely shortens the interval over which the function can be recovered.

\smallskip

\noindent\textbf{Redundancy as a model test.}
If (\ref{eq:data}) is recorded at two levels $s_0\ne s_1$, each independently determines the
same $D(t)$. The system is overdetermined, and the agreement of the two reconstructions is not
a redundancy to be discarded but a falsifiable test of the model's hypotheses --- constant
$\sigma$, deterministic $r$, no dividends. Systematic disagreement is evidence against the
model rather than against the data, and it is precisely what practitioners detect through
parity checks.

\section{Two refinements of the problem statement}\label{sec:refine}

\subsection{Observation along the realized price trajectory}\label{sec:curve}

In the inverse problem described by equations (\ref{eq:pde})–(\ref{eq:growth}) and condition (\ref{eq:data}), observation takes place at a fixed level $s_0$. Under market conditions, the premium is observed along the realized trajectory of the underlying asset. Let $\gamma\in C^1[0,T]$; we replace condition (\ref{eq:data}) with
\begin{equation}\label{eq:curve-data}
V\bigl(\gamma(t),t\bigr)=\varphi(t),\qquad t\in[0,T].
\end{equation}
In this subsection, we assume the existence of a uniform ``in-the-money'' margin:
\begin{equation}\label{eq:margin}
\gamma(t)\ge K+c\quad\text{for all }t\in[0,T],\qquad c>0 .
\end{equation}
Let $\gamma_+=\max_{[0,T]}\gamma$ and $L_c=\ln(1+c/K)>0$, such that
$\ln\bigl(\gamma(t)/K\bigr)\ge L_c$ on the interval $[0,T]$. For $D\in(0,1]$ and $t\in[0,T)$, let us define (setting $\tau=T-t$):
\begin{gather}
\Phi_\gamma(D;t)=\gamma(t)N(d_1^\gamma)-KD\,N(d_2^\gamma),\qquad
d^\gamma_{1,2}=\frac{\ln\bigl(\gamma(t)/(KD)\bigr)\pm\frac12\sigma^2\tau}{\sigma\sqrt\tau},
\label{eq:Phi-gamma}\\
\Theta_\gamma(D;t)=\frac{\gamma(t)\,\sigma\,n(d_1^\gamma)}{2\sqrt\tau},\qquad
\mu_\gamma=\inf\Bigl\{N\bigl(d_2^\gamma(D;t)\bigr):\ t\in[0,T),\ D\in[e^{-\bar rT},1]\Bigr\}.
\label{eq:mu-gamma}
\end{gather}
Thus, $\Phi_\gamma(D;t)$ coincides with the function $\Phi(D;t)$ from (\ref{eq:Phi}) with $s_0$ replaced by $\gamma(t)$, and
relation (\ref{eq:curve-data}) takes the form $\Phi_\gamma\bigl(D(t);t\bigr)=\varphi(t)$.

In this context, two identities are used repeatedly. Analogously to (\ref{eq:identity}), the equality $\gamma(t)\,n(d^\gamma_1)=KD\,n(d^\gamma_2)$ holds. It follows that:
\begin{equation}\label{eq:partials}
\partial_D\Phi_\gamma=-KN(d^\gamma_2),\qquad
\frac{d}{dt}\Phi_\gamma(D;t)\Big|_{D=\text{const}}
=-\Theta_\gamma(D;t)+N(d^\gamma_1)\,\gamma'(t).
\end{equation} 
The second identity follows from $\partial_s\bigl[sN(d_1)-KDN(d_2)\bigr]=N(d_1)$
(Proposition~\ref{prop:econ}(iii)) and from (\ref{eq:theta}).

\begin{proposition}[Observation along a curve]\label{prop:curve}
Let $\gamma\in C^1[0,T]$ satisfy (\ref{eq:margin}), and let $\varphi$ be given.

\begin{enumerate}
\item[(a)] \emph{Uniqueness.} The inverse problem (\ref{eq:pde})--(\ref{eq:growth}), (\ref{eq:curve-data})
  has at most one solution $r\in R$. This holds for every $\gamma>0$;
  condition (\ref{eq:margin}) is not needed.
\item[(b)] \emph{Existence.} The problem has a solution $r\in R$ if and only if
  \begin{enumerate}
  \item[(i)] $\varphi\in C^1[0,T]$ and $\varphi(T)=\gamma(T)-K$;
  \item[(ii)] $\Phi_\gamma(1;t)\le\varphi(t)<\gamma(t)$ for all $t\in[0,T)$;
  \item[(iii)] if $\hat D(t)\in(0,1]$ is the root of $\Phi_\gamma(\hat D;t)=\varphi(t)$ and
  $\hat d^\gamma_{1,2}=d^\gamma_{1,2}|_{D=\hat D(t)}$, then for $t\in[0,T)$
  \[
    -\Theta_\gamma(\hat D;t)-\bar rK\hat D\,N(\hat d^\gamma_2)
    \le\varphi'(t)-N(\hat d^\gamma_1)\,\gamma'(t)
    \le-\Theta_\gamma(\hat D;t).
  \]
  \end{enumerate}
  In this case, the solution is unique and has the form
\begin{equation}\label{eq:recon-gamma}
r(t)=-\frac{1}{\hat D(t)}\cdot
\frac{\Theta_\gamma(\hat D;t)+\varphi'(t)-N(\hat d^\gamma_1)\,\gamma'(t)}{K\,N(\hat d^\gamma_2)},
\qquad
r(T)=-\frac{\varphi'(T)-\gamma'(T)}{K}.
\end{equation}
\end{enumerate}

\emph{Conditioning of the first stage.} Let
$\kappa_\gamma(t)=\bigl(KN(d^\gamma_2)\bigr)^{-1}$, evaluated at $D(t)$. Then
$\kappa_\gamma(t)\le1/(K\mu_\gamma)$ on the interval $[0,T)$, and $\kappa_\gamma(t)\to1/K$
at an exponential rate as $t\to T^-$:
\[
0\le\kappa_\gamma(t)-\frac1K\le\frac{4\sigma\sqrt{T-t}}{\sqrt{2\pi}\,K L_c}
\exp\Bigl(-\frac{L_c^2}{8\sigma^2(T-t)}\Bigr),
\qquad T-t\le\frac{L_c}{2\sigma C_1},
\]
where $C_1=(\bar r+\sigma^2/2)/\sigma$.

 \emph{Lower bound for $\mu_\gamma$.}
\begin{equation}\label{eq:mu-bound}
\mu_\gamma\ \ge\ \mu_c:=N\biggl(\frac{L_c-\frac12\sigma^2T}{\sigma\sqrt T}\biggr)>0 .
\end{equation}
Unlike (\ref{eq:mu}), this is an inequality rather than an explicit formula for $\mu_\gamma$.

 \emph{Conditional stability.} Let $r_1,r_2\in R_M$ and let
$\varphi_i(t)=V_i(\gamma(t),t)$ be their data on the same curve $\gamma$,
with $\delta=\|\varphi_1-\varphi_2\|$. Then the estimate (\ref{eq:31}) holds when
$\mu$ is replaced by $\mu_\gamma$, and consequently, when $\mu$ is replaced by $\mu_c$.
\end{proposition}

\begin{proof}
\emph{(a)} For each fixed $t\in[0,T)$, it follows from (\ref{eq:partials}) that
$\partial_D\Phi_\gamma=-KN(d^\gamma_2)<0$ for any value $\gamma(t)>0$. Consequently,
$D(t)$ is uniquely determined by the value $\varphi(t)$, and $r=(\ln D)'$ is determined
in exactly the same way as in Theorem~\ref{thm:uniq}.

\emph{(b)} The proof of Theorem~\ref{thm:exis} carries over to this case if $\Phi$ is replaced by
$\Phi_\gamma$. Only two points need to be verified.

First, the behavior as $t\to T^-$. In formula (\ref{eq:m-tau}), the role of
$a_0=\ln(s_0/K)$ is played by the value $\ln\bigl(\gamma(t)/K\bigr)\ge L_c$. Therefore,
$d^\gamma_1\ge d^\gamma_2\ge m_c(\tau):=L_c/(\sigma\sqrt\tau)-\sigma\sqrt\tau/2$. The estimates (\ref{eq:Phi-est}) and (\ref{eq:Theta-est}) remain valid if, in the constants, $s_0$ is replaced by $\gamma_+$ and $a_0$ by $L_c$. Consequently, the following relations hold uniformly for $D\in(0,1]$:
\[
\Phi_\gamma(D;t)-\bigl(\gamma(t)-KD\bigr)\to0,\qquad
N(d^\gamma_2)\to1,\qquad \Theta_\gamma(D;t)\to0\qquad(t\to T^-).
\]
Given the condition $\gamma(t)\to\gamma(T)$, this replaces relation (\ref{eq:expiry}).

Secondly, we apply the chain rule. Differentiating $\varphi(t)=\Phi_\gamma(D(t);t)$ and using
(\ref{eq:partials}) and $D'=rD$, we obtain
\[
\varphi'(t)=-KN(d^\gamma_2)\,r(t)D(t)-\Theta_\gamma(D;t)+N(d^\gamma_1)\gamma'(t),
\]
which replaces (\ref{star}).

The necessity of condition (iii) follows from the fact that $0\le r\le\bar r$. The necessity of condition (i) follows from
the limit relations cited above, according to which $\varphi'(t)-\gamma'(t)\to-Kr(T)$ and
$\varphi(T)=(\gamma(T)-K)^+=\gamma(T)-K$. Regarding sufficiency,
the function $F(D,t)=\Phi_\gamma(D;t)-\varphi(t)$ belongs to class $C^1$ since $\gamma\in C^1$;
therefore, the implicit function theorem applies (as in step 2). Steps 3–5 remain unchanged,
except that $\varphi'$ is replaced by $\varphi'-N(\hat d^\gamma_1)\gamma'$. In step 4,
the limit $\varphi(t)\to\gamma(T)-KL$, combined with condition (i), leads to the conclusion that $L=1$.
Formula (\ref{eq:recon-gamma}) represents the result of solving the last
expression for $r$.

 The estimate $\kappa_\gamma\le1/(K\mu_\gamma)$ holds by the definition of
$\mu_\gamma$, since $D(t)\in[e^{-\bar rT},1]$ by virtue of (\ref{eq:Dprops}). For the limiting case, we write
$d^\gamma_2=\ln(\gamma(t)/K)/(\sigma\sqrt\tau)+\varepsilon(\tau)$, where
$|\varepsilon(\tau)|\le C_1\sqrt\tau$, as in (\ref{eq:d2split}). Since
$\ln(\gamma(t)/K)\ge L_c$, the argument for the case $s_0>K$ from the proof of
Theorem~\ref{thm:cond} applies verbatim, provided $L$ is replaced by $L_c$.

 According to (\ref{eq:Phi-gamma}), the quantity $d^\gamma_2$ increases with $\gamma(t)$ and decreases with $D$. For $D\le1$ and $\gamma(t)\ge K+c$, this yields
\[
d^\gamma_2(D;t)\ \ge\ m_c(\tau)=\frac{L_c}{\sigma\sqrt\tau}-\frac{\sigma\sqrt\tau}{2},
\qquad \tau=T-t\in(0,T].
\]
The function $m_c$ is decreasing on $(0,T]$, so $m_c(\tau)\ge m_c(T)$, and
relation (\ref{eq:mu-bound}) follows from the monotonicity of the function $N$. In the general case, the infimum in (\ref{eq:mu-gamma}) is not attained at $t=0$: the time instant that yields the minimum depends on the entire trajectory $\gamma$. This is precisely why, for a non-constant function $\gamma$, equality (\ref{eq:mu}) is replaced by an inequality.

 We repeat the proof of Theorem~\ref{thm:hoelder}, replacing $\Phi$ with $\Phi_\gamma$.
Both quantities are evaluated at the same point $\gamma(t)$. Consequently, by the mean value theorem in the domain $D$,
\[
|\varphi_1(t)-\varphi_2(t)|=KN\bigl(d^\gamma_2(\theta(t);t)\bigr)\,|D_1(t)-D_2(t)|
\ge K\mu_\gamma\,|D_1(t)-D_2(t)|.
\]
The remainder of the proof (Lemma~\ref{lem:landau}) remains unchanged.
\end{proof}

\subsection{Recovery without using volatility}

In inverse problem  (\ref{eq:pde})--(\ref{eq:growth}), (\ref{eq:data}), the parameter $\sigma$ is assumed to be known; an incorrect specification of $\sigma$ leads to a bias in the estimate of the recovered rate via relation \eqref{eq:Phi}. This dependence can be completely eliminated.

\begin{theorem}[Parity-based recovery]\label{thm:parity}
Let call and put option premiums with the same level and strike be observed:
$\varphi_{C}(t)=V^{\mathrm{call}}(s_{0},t)$ and $\varphi_{P}(t)=V^{\mathrm{put}}(s_{0},t)$.
Then
\begin{equation}\label{eq:parity}
D(t)=\frac{s_{0}-\varphi_{C}(t)+\varphi_{P}(t)}{K},\qquad
r(t)=\frac{d}{d t}\ln\frac{s_{0}-\varphi_{C}(t)+\varphi_{P}(t)}{K} .
\end{equation}
The determination of the value $D$ is linear, exact, and independent of $\sigma$; the error amplification factor is $1/K$ uniformly in $t$ and $s_0$, with no degeneracy occurring at expiration or in the ``out-of-the-money'' state.
\end{theorem}

\begin{proof}
This follows directly from Proposition~\ref{prop:econ}(iv). The mapping $(\varphi_C,\varphi_P)\mapsto D$ is
affine with a factor of $1/K$; therefore,
$\|D_1-D_2\|\le K^{-1}\bigl(\|\varphi_C^1-\varphi_C^2\|+\|\varphi_P^1-\varphi_P^2\|\bigr)$.
\end{proof}

\section{Conclusions and Open Problems}\label{diss}

An economically admissible forward problem for equation (\ref{eq:bs}) is the problem with a prescribed terminal condition within the growth class (\ref{eq:growth}), with no conditions imposed on the degenerate boundary $s=0$ and with the coefficient satisfying $r \ge 0$. This problem is well-posed, and its solution satisfies model-independent price constraints and the put-call parity relation.

An economically admissible inverse problem is the recovery of the parameter $r$ from the time dependence of the premium of a single ``in-the-money'' option over the entire interval $[0,T]$. The problem has a unique solution, allows for recovery via the explicit formula (\ref{eq:recon}), is ill-posed with a loss of exactly one derivative, and exhibits conditional Hölder stability with an exponent of $1/2$ on the set $R_M$. Three conditions—easily overlooked—prove to be essential rather than merely formal: the observation must pertain to the ``in-the-money'' region (Theorem~\ref{thm:cond}), represent a trajectory in the variable $t$ rather than an instantaneous snapshot in $s$ (Theorem~\ref{thm:snapshot}), and cover the entire interval over which the function $r$ is sought (Theorem~\ref{thm:causal}). In cases where both call and put options are quoted, Theorem~\ref{thm:parity} replaces all the above with a precisely defined formula that is independent of volatility and possesses optimal conditioning.

A number of questions remain open. \begin{enumerate}
\item Simultaneous recovery of $r(t)$ and $\sigma(t)$ from two trajectories: Lemma~\ref{lem:reduction} no longer allows the problem to be reduced to a simpler one, and the question of parameter identifiability is non-trivial. 

\item The case $r=r(s,t)$, where the Euler structure is violated and problem reduction is impossible; here, one should expect difficulties characteristic of two-dimensional inverse problems.

\item Extension to American contracts, where the presence of a free boundary renders the data a non-smooth functional of $r$, and the implicit function theorem—underlying Theorem~\ref{thm:exis}—fails at the exercise boundary.

\item A stochastic formulation in which $r$ is a random process rather than a function; in this case, the identification problem reduces to a filtering problem, and the resulting Hölder-type estimate should have a statistical analogue in the form of a minimax convergence rate.
\end{enumerate}

\section*{Funding}

The work of the first author was supported by the Ministry of Higher Education, Science and Innovation of the Republic of Uzbekistan, Grant No. FL-11525098872.

\section*{Conflict of interest}

The authors declare that they have no conflicts of interest.


\begin{thebibliography}{99}

\bibitem{BS} Black F and Scholes M 1973 The pricing of options and corporate liabilities
{\it J. Political Econ.} {\bf 81} 637--54

\bibitem{Merton} Merton R C 1973 Theory of rational option pricing
{\it Bell J. Econ. Manage. Sci.} {\bf 4} 141--83

\bibitem{RM} Rodrigo M R and Mamon R S 2006 An alternative approach to solving the
Black--Scholes equation with time-varying parameters {\it Appl. Math. Lett.} {\bf 19} 398--402

\bibitem{LRS} Lavrentiev M M, Romanov V G and Shishatskii S P 1986 {\it Ill-Posed Problems of
Mathematical Physics and Analysis} (Translations of Mathematical Monographs vol 64)
(Providence, RI: American Mathematical Society)

\bibitem{Isakov} Isakov V 2017 {\it Inverse Problems for Partial Differential Equations}
3rd edn (Cham: Springer)

\bibitem{TA} Tikhonov A N and Arsenin V Ya 1977 {\it Solutions of Ill-Posed Problems}
(Washington, DC: Winston \& Sons)

\bibitem{EHN} Engl H W, Hanke M and Neubauer A 1996 {\it Regularization of Inverse Problems}
(Dordrecht: Kluwer)

\bibitem{Dupire} Dupire B 1994 Pricing with a smile {\it Risk} {\bf 7} 18--20

\bibitem{BI97} Bouchouev I and Isakov V 1997 The inverse problem of option pricing
{\it Inverse Problems} {\bf 13} L11--17

\bibitem{BI} Bouchouev I and Isakov V 1999 Uniqueness, stability and numerical methods for the
inverse problem that arises in financial markets {\it Inverse Problems} {\bf 15} R95--116

\bibitem{LO} Lagnado R and Osher S 1997 A technique for calibrating derivative security pricing
models: numerical solution of an inverse problem {\it J. Comput. Finance} {\bf 1} 13--25

\bibitem{JT} Jiang L and Tao Y 2001 Identifying the volatility of underlying assets from option
prices {\it Inverse Problems} {\bf 17} 137--55

\bibitem{Crepey} Cr\'epey S 2003 Calibration of the local volatility in a generalized
Black--Scholes model using Tikhonov regularization {\it SIAM J. Math. Anal.} {\bf 34} 1183--206

\bibitem{EE} Egger H and Engl H W 2005 Tikhonov regularization applied to the inverse problem of
option pricing: convergence analysis and rates {\it Inverse Problems} {\bf 21} 1027--45

\bibitem{HH} Hein T and Hofmann B 2003 On the nature of ill-posedness of an inverse problem
arising in option pricing {\it Inverse Problems} {\bf 19} 1319--38

\bibitem{DYY} Deng Z-C, Yu J-N and Yang L 2008 An inverse problem of determining the implied
volatility in option pricing {\it J. Math. Anal. Appl.} {\bf 340} 16--31

\bibitem{DSZ} De Cezaro A, Scherzer O and Zubelli J P 2012 Convex regularization of local
volatility models from option prices: convergence analysis and rates
{\it Nonlinear Anal.} {\bf 75} 2398--415

\bibitem{Isakov14} Isakov V 2014 Recovery of time dependent volatility coefficient by
linearization {\it Evol. Equ. Control Theory} {\bf 3} 119--34

\bibitem{GV20} Georgiev S G and Vulkov L G 2020 Computational recovery of time-dependent
volatility from integral observations in option pricing {\it J. Comput. Sci.} {\bf 39} 101054

\bibitem{LD} Liu Q and Dou F 2026 Reconstructing the time-independent volatility in
Black--Scholes equation {\it Math. Comput. Simul.} {\bf 239} 135--54

\bibitem{KSGK} Klibanov M V, Shananin A A, Golubnichiy K V and Kravchenko S M 2022 Forecasting
stock options prices via the solution of an ill-posed problem for the Black--Scholes equation
{\it Inverse Problems} {\bf 38} 115008

\bibitem{KKY} Korolev Y, Kubo H and Yagola A G 2012 Parameter identification problem for a
parabolic equation---application to the Black--Scholes option pricing model
{\it J. Inverse Ill-Posed Probl.} {\bf 20} 327--37

\bibitem{MO} Mitsuhiro M and Ota Y 2015 Recovery of foreign interest rates from exchange binary
options {\it Comput. Technol. Appl.} {\bf 6} 76--88

\bibitem{OJM} Ota Y, Jiang Y and Maki D 2022 Parameters identification for an inverse problem
arising from a binary option using a Bayesian inference approach (arXiv:2205.11012)

\bibitem{DZY} Deng Z-C, Zhao X-Y and Yang L 2021 An inverse problem of reconstructing option
drift rate from market observation data {\it Bound. Value Probl.} {\bf 2021} 37

\bibitem{SDLC} Song M-M, Deng Z-C, Li X and Cui Q 2025 Convergence analysis of option drift rate
inverse problem based on degenerate parabolic equation {\it Results Appl. Math.} {\bf 26} 100561

\bibitem{GV23} Georgiev S G and Vulkov L G 2023 Recovering the time-dependent volatility and
interest rate in European options from nonlocal price measurements by adjoint equation
optimization {\it Advanced Computing in Industrial Mathematics (BGSIAM 2020)} (Studies in
Computational Intelligence vol 1076) (Cham: Springer) pp 45--55

\bibitem{CLX94} Cannon J R, Lin Y and Xu S 1994 Numerical procedures for the determination
of an unknown coefficient in semi-linear parabolic differential equations
\textit{Inverse Problems} \textbf{10} 227--43

\bibitem{Kam20} Kamynin V L 2020 The inverse problem of simultaneous determination of the
two time-dependent lower coefficients in a nondivergent parabolic equation in the plane
\textit{Math. Notes} \textbf{107} 93--104

\bibitem{HLI14} Hussein M S, Lesnic D and Ivanchov M I 2014 Simultaneous determination of
time-dependent coefficients in the heat equation \textit{Comput. Math. Appl.}
\textbf{67} 1065--91

\bibitem{DJ22} Durdiev D K and Jumaev J J 2022 Memory kernel reconstruction problems in the
integro-differential equation of rigid heat conductor \textit{Math. Methods Appl. Sci.}
\textbf{45} 8374--88

\bibitem{DJA23} Durdiev D K, Jumaev J J and Atoev D D 2023 Inverse problem on determining
two kernels in integro-differential equation of heat flow \textit{Ufa Math. J.}
\textbf{15}(2) 119--34

\bibitem{GorenfloVessella}
Brunner H 2017 \textit{Volterra Integral Equations: An Introduction to Theory and Applications}
(Cambridge: Cambridge University Press)

\bibitem{Kolmogorov} Kolmogorov A N 1939 On inequalities between upper bounds of successive
derivatives of an arbitrary function on an infinite interval {\it Uchen. Zap. MGU} {\bf 30}
3--16

\bibitem{Fichera} Fichera G 1956 Sulle equazioni differenziali lineari ellittico-paraboliche
del secondo ordine {\it Atti Accad. Naz. Lincei Mem.} {\bf 5} 1--30

\bibitem{OR} Oleinik O A and Radkevich E V 1973 {\it Second Order Equations with Nonnegative
Characteristic Form} (New York: Plenum)

\bibitem{Friedman} Friedman A 1964 {\it Partial Differential Equations of Parabolic Type}
(Englewood Cliffs, NJ: Prentice-Hall)

\bibitem{Feller1968} Feller  W 1968 \emph{An Introduction to Probability Theory      and Its Applications}, Vol.~I, 3rd ed., Wiley, New York.

\end{thebibliography}
\end{document}